\documentclass[sigconf,screen]{acmart}

\usepackage{booktabs}
\usepackage{array}
\usepackage{xurl}
\usepackage{tikz}
\usetikzlibrary{arrows.meta,calc}
\definecolor{wsaBlue}{HTML}{004488}
\definecolor{wsaGold}{HTML}{DDAA33}
\definecolor{wsaInk}{HTML}{1B1F24}
\definecolor{wsaMuted}{HTML}{5A6270}
\definecolor{wsaRule}{HTML}{9AA3AF}
\definecolor{wsaPanel}{HTML}{EEF2F6}

\newcommand{\annCheckN}{100}

\newcommand{\annDescFaithfulPct}{98}

\newcommand{\annGenreCorrectPct}{88}

\newcommand{\annotatedSharePct}{1.6}
\newcommand{\bmEnglish}{0.319}
\newcommand{\bmNonEnglish}{0.197}

\newcommand{\capPerDomain}{three}

\newcommand{\ccEnglishPct}{42.7}
\newcommand{\covBraveTopK}{20}

\newcommand{\covMissIdfPct}{64}
\newcommand{\covMissIdfPctHi}{71}
\newcommand{\covMissIdfPctLo}{56}

\newcommand{\covMissLlmPct}{60}
\newcommand{\covMissLlmPctHi}{68}
\newcommand{\covMissLlmPctLo}{52}
\newcommand{\covScoredIdf}{62}
\newcommand{\covScoredLlm}{61}
\newcommand{\covSearchIgnored}{20}
\newcommand{\covSiteTopK}{10}
\newcommand{\covSites}{100}
\newcommand{\dropHomepageBM}{0.015}
\newcommand{\dropHomepageDense}{0.079}
\newcommand{\dropHomepageRerank}{0.088}
\newcommand{\dropQbsBM}{0.040}
\newcommand{\dropQbsDense}{0.147}
\newcommand{\dropQbsRerank}{0.180}
\newcommand{\funnelPopularHomeFails}{12.2}
\newcommand{\funnelPopularRobotsHome}{0.7}
\newcommand{\funnelPopularRobotsSearch}{13.6}
\newcommand{\funnelPopularRobotsUnreachable}{15.3}
\newcommand{\funnelPopularSearchFails}{4.9}
\newcommand{\funnelPopularWorks}{53.3}
\newcommand{\funnelRandomHomeFails}{6.2}
\newcommand{\funnelRandomRobotsHome}{0.6}
\newcommand{\funnelRandomRobotsSearch}{5.3}
\newcommand{\funnelRandomRobotsUnreachable}{20.5}
\newcommand{\funnelRandomSearchFails}{4.3}
\newcommand{\funnelRandomWorks}{63.1}
\newcommand{\genrePopBusiness}{9.2}
\newcommand{\genrePopEducation}{10.5}
\newcommand{\genrePopHealth}{3.7}
\newcommand{\genrePopHome}{1.1}

\newcommand{\genrePopShops}{9.4}
\newcommand{\genrePopTechnology}{9.7}
\newcommand{\genreRandBusiness}{16.9}
\newcommand{\genreRandEducation}{4.5}
\newcommand{\genreRandHealth}{7.3}
\newcommand{\genreRandHome}{7.5}

\newcommand{\genreRandShops}{9.5}
\newcommand{\genreRandTechnology}{1.9}

\newcommand{\kappaQuadHuman}{0.685}
\newcommand{\kappaQuadHumanHi}{0.787}
\newcommand{\kappaQuadHumanLo}{0.573}
\newcommand{\kappaQuadOpus}{0.812}
\newcommand{\kappaQuadOpusHi}{0.848}
\newcommand{\kappaQuadOpusHuman}{0.600}

\newcommand{\kappaQuadOpusLo}{0.765}
\newcommand{\kappaSameView}{0.930}
\newcommand{\kappaViews}{0.949}

\newcommand{\langPopularDe}{4.8}
\newcommand{\langPopularEn}{43.3}
\newcommand{\langPopularEs}{4.5}
\newcommand{\langPopularFr}{4.3}
\newcommand{\langPopularNone}{23.1}
\newcommand{\langPopularOther}{19.9}
\newcommand{\langRandomDe}{8.2}
\newcommand{\langRandomEn}{35.9}
\newcommand{\langRandomEs}{5.2}
\newcommand{\langRandomFr}{7.3}
\newcommand{\langRandomNone}{18.1}
\newcommand{\langRandomOther}{25.3}
\newcommand{\looDropMax}{0.127}
\newcommand{\looDropMin}{0.040}
\newcommand{\nAnnotated}{130,484}
\newcommand{\nAnnotatedRound}{130k}
\newcommand{\nBenchSites}{130,484}

\newcommand{\nCore}{235,589}
\newcommand{\nCorePopular}{99,515}
\newcommand{\nCoreRandom}{31,574}
\newcommand{\nDomains}{6,713,767}
\newcommand{\nFedWeb}{75}

\newcommand{\nGenLanguages}{44}
\newcommand{\nGenQueries}{286}
\newcommand{\nGenreLabels}{26}
\newcommand{\nInputFiles}{2,194}
\newcommand{\nInputRecords}{10,081,308}
\newcommand{\nJudgedPairs}{33,075}
\newcommand{\nOffList}{4}

\newcommand{\nOkRandom}{31,574}
\newcommand{\nOneSiteDomains}{6,222,728}
\newcommand{\nOrcas}{225}
\newcommand{\nOverlap}{1,187}
\newcommand{\nPairsHuman}{100}
\newcommand{\nPairsOpus}{200}
\newcommand{\nPairsViews}{100}
\newcommand{\nPopularSet}{186,776}
\newcommand{\nQueries}{586}
\newcommand{\nRandomSet}{50,000}
\newcommand{\nRealQueries}{300}

\newcommand{\nSearchReachedRandom}{33,707}
\newcommand{\nSites}{7,941,993}
\newcommand{\nSitesRound}{7.9 million}
\newcommand{\nSkipped}{434,155}
\newcommand{\ndcgAllBM}{0.276}

\newcommand{\ndcgAllRerank}{0.669}

\newcommand{\nqAll}{583}
\newcommand{\nqGenerated}{285}
\newcommand{\nqPopular}{581}
\newcommand{\nqRandom}{507}
\newcommand{\nqReal}{298}
\newcommand{\pRepresentationBound}{0.001}
\newcommand{\pStepsBound}{0.001}

\newcommand{\qbsShare}{57.8}

\newcommand{\searchAnswersRandom}{93.7}
\newcommand{\singleJudgeRerankMax}{0.690}
\newcommand{\singleJudgeRerankMin}{0.650}
\newcommand{\worksRandomHi}{63.6}
\newcommand{\worksRandomLo}{62.7}

\newcommand{\cell}[2]{\csname ndcg#1#2\endcsname{} {\scriptsize[\csname ndcg#1#2Lo\endcsname,\csname ndcg#1#2Hi\endcsname]}}
\newcommand{\bcell}[2]{\textbf{\csname ndcg#1#2\endcsname} {\scriptsize[\csname ndcg#1#2Lo\endcsname,\csname ndcg#1#2Hi\endcsname]}}

\setcopyright{none}
\renewcommand\footnotetextcopyrightpermission[1]{}
\acmConference[Preprint]{Preprint}{}{}
\acmISBN{}
\acmDOI{}

\begin{document}

\title[WebSearchActions: Harnessing Site Search Endpoints for Agentic and Federated Search]{WebSearchActions: Harnessing Site Search Endpoints\\for Agentic and Federated Search}

\author{Michael Dinzinger}
\orcid{0009-0003-1747-5643}
\email{michael.dinzinger@uni-passau.de}
\affiliation{\institution{University of Passau}\city{Passau}\country{Germany}}
\author{Saber Zerhoudi}
\orcid{0000-0003-2259-0462}
\email{saber.zerhoudi@uni-passau.de}
\affiliation{\institution{University of Passau}\city{Passau}\country{Germany}}
\author{Michael Granitzer}
\orcid{0000-0003-3566-5507}
\email{michael.granitzer@uni-passau.de}
\affiliation{\institution{University of Passau}\city{Passau}\country{Germany}}
\affiliation{\institution{Interdisciplinary Transformation University Austria (IT:U)}\city{Linz}\country{Austria}}

\begin{abstract}
LLM agents increasingly search on their own while they solve a task, which is known as agentic
search.
They usually query one general web search engine, although many websites run their own search,
which reaches pages that the general engine misses.
We propose to use these site search engines for federated search over the open web and to find
them through SearchAction markup from schema.org, with which a website declares a URL template for
its own search.
To the best of our knowledge, we are the first to use this markup as a source of search endpoints
for federated search.
As a first step, we build WebSearchActions from the latest Web Data Commons release (2024), a
registry of \nSites{} declared endpoints on \nDomains{} domains, and we test and describe with an
LLM a core of \nAnnotated{} sites with a working endpoint.
Web search misses much of their content: on average, \covMissIdfPct\% of a site's own
top-\covSiteTopK{} search results are missing from Brave web search restricted to that site.
We also release a benchmark for site selection, the federated-search task of choosing the right
site for an information need, with \nQueries{} queries and validated LLM relevance labels.
On it, an LLM reranker reaches an nDCG@10 of \ndcgAllRerank{}, while the word-matching baseline
BM25 reaches only \ndcgAllBM{}.
\end{abstract}



\maketitle
\makeatletter
\fancypagestyle{standardpagestyle}{%
  \fancyhf{}\renewcommand{\headrulewidth}{\z@}\renewcommand{\footrulewidth}{\z@}%
  \fancyhead[LO]{\@headfootfont\shorttitle}%
  \fancyhead[RE]{\@headfootfont\@shortauthors}%
  \fancyhead[LE,RO]{\@headfootfont Preprint}%
  \fancyfoot[C]{\footnotesize\thepage}}
\pagestyle{standardpagestyle}
\makeatother

\section{Introduction}
\begin{figure}[t]
\centering
{\setlength{\fboxsep}{0pt}\fcolorbox{black!25}{white}{\includegraphics[width=\dimexpr\linewidth-2\fboxrule]{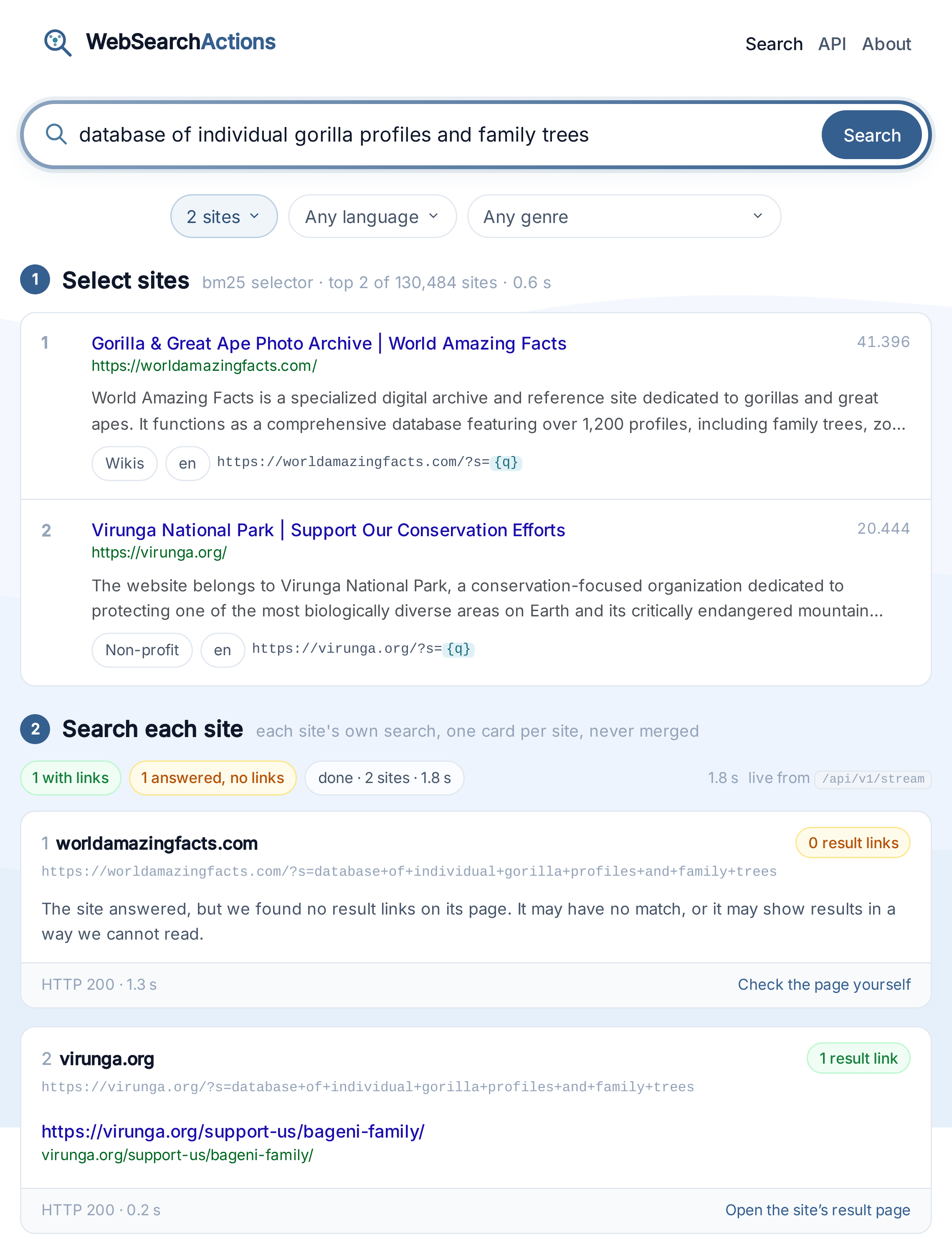}}}
\caption{Our search service for one information need. Step 1 selects sites by their records, which hold
the genre, language, LLM description and URL template. Step 2 searches each selected site
through its own search. In the benchmark, rerank ranks virunga.org first, and the judges label
it 3 (excellent).}
\label{fig:example}
\end{figure}

LLM agents increasingly search on their own: they decide when to search, write their own queries
and read the results, which is known as agentic search~\cite{Zhang2024AgenticIR}.
They usually use one general web search engine.
Many websites, however, also run their own search, and this site search reaches pages that a
general engine does not index or does not rank high.
We measure this gap on random sites: on average, \covMissIdfPct\% of a site's own
top-\covSiteTopK{} search results are missing from the top \covBraveTopK{} Brave results for that
site (Section~\ref{sec:analysis}).
An agent that wants to use site search therefore needs a list of sites with working search
endpoints and a way to choose the right site for an information need.
This is federated search, in which a broker selects the search engines that suit a query
(resource selection) and then sends the query to them~\cite{Shokouhi2011}.
So far, federated search has worked over small sets of engines that organisers chose by
hand~\cite{Demeester2014FedWeb}; with the agent as the broker, the open web itself can become the
set of engines.

A website can declare such an endpoint with SearchAction markup from schema.org, the
vocabulary of structured data that pages embed for search engines.
The markup gives a URL template, that is, a search URL with a placeholder that the agent replaces
with its query.
Figure~\ref{fig:example} shows an example that we follow through the paper.
Google used this markup for its sitelinks search box and removed that feature in November
2024~\cite{GoogleSitelinks2024}, but the markup remains on the web, and Web Data
Commons (WDC) extracts it from the Common Crawl web archive~\cite{Meusel2014WDC,WDC2024}.
To the best of our knowledge, we are the first to use this markup as a source of search endpoints
for federated search.
We see this as a first step towards truly federated search over the open web and make three
contributions:
\begin{itemize}
\item \textbf{WebSearchActions}, a registry of \nSitesRound{} declared site search endpoints,
  with a validated core of \nAnnotatedRound{} working and annotated sites
  (Sections~\ref{sec:construction} and~\ref{sec:analysis}).\footnote{Data (CC BY 4.0):
  \url{https://huggingface.co/datasets/aaire/websearchactions}}
\item A \textbf{site-selection benchmark} with \nQueries{} queries, whose relevance labels come
  from LLM judges that we validate against human and Claude Opus labels, together with a tool
  that judges new runs (Section~\ref{sec:site-selection}).\footnote{Code:
  \url{https://github.com/AAIRE-Agents-AI-and-Retrieval/websearchactions}}
\item A public \textbf{search service} on the registry.\footnote{Website: \url{https://websearchactions.ourrs.eu}}
  On its website, a person states a need and watches the selected sites being searched live,
  each through its own search (Figure~\ref{fig:example}). Agents run the same two steps through
  an MCP server, a REST API and an agent skill.
\end{itemize}
It serves agent builders, who gain site search as a tool, and IR researchers who study federated search.

\section{Related Work}
\paragraph{Schema.org and Web Data Commons.}
Web Data Commons (WDC) is a research project that extracts the structured data embedded in the
pages of Common Crawl, such as schema.org markup, and publishes it as open datasets~\cite{Meusel2014WDC}.
Studies track the adoption of schema.org~\cite{Meusel2015Adoption,Guha2016}, and datasets
such as our WebFAQ build on a single type~\cite{Dinzinger2025WebFAQ,Dinzinger2026WebFAQ2}.
We found no study that tests whether declared SearchAction endpoints actually work.

\paragraph{Federated search and resource selection.}
In federated search, resource selection ranks a set of search engines by how well each can
answer a query~\cite{Shokouhi2011}.
The TREC FedWeb tracks used about 150 real engines that the organisers had
chosen~\cite{Demeester2014FedWeb}.
FeB4RAG builds engines from BEIR collections for retrieval-augmented
generation~\cite{Wang2024FeB4RAG}, ReSLLM uses LLMs as selectors~\cite{Wang2025ReSLLM}, and RAGRoute learns a light router over
federated sources~\cite{Dhasade2025RAGRoute}.
In our setting, the search engines are not chosen by organisers but are the own search of
independent websites, which anyone can run and which we find through their markup.
These sites give no collection statistics, so we describe each site from its homepage and compare
this with query-based sampling~\cite{Callan2001QBS} in Section~\ref{sec:site-selection}.

\paragraph{Tool retrieval and site interfaces.}
Tool-use benchmarks collect APIs from marketplaces or libraries~\cite{Qin2024ToolLLM,Patil2024Gorilla},
and ToolRet evaluates how well retrieval models select tools~\cite{Shi2025ToolRet}.
In our registry, every tool has the same type, a search template, so selection depends on what
the site holds and not on what the tool does.
OpenSearch description documents~\cite{OpenSearch2005}
also describe sites for machines, but sites must publish them for this purpose.
NLWeb lets each site host its own endpoint for agents~\cite{NLWeb2025}, whereas we collect the
endpoints that sites already declare.

\section{Dataset Construction}
\label{sec:construction}

\paragraph{Source and extraction.}
We start from the SearchAction subset of the latest WDC schema.org release (2024), which WDC
extracted from the October 2024 Common Crawl~\cite{WDC2024}.
From its \nInputFiles{} files we extract \nInputRecords{} SearchAction records, each with its URL
template, the website URL and the declared language (\texttt{inLanguage}).

\paragraph{Global de-duplication.}
Many records describe the same endpoint, so we group them into \emph{sites}.
A site is one pair of a registrable domain and a normalised template, where the registrable
domain is the part of a host name that an owner can register (such as \texttt{example.co.uk}),
as given by the public-suffix list.
We skip \nSkipped{} records without a usable template and group the rest into \nSites{} sites on
\nDomains{} registrable domains.
We release this full registry as declared, without fetching the endpoints.

\paragraph{Core selection.}
We validate and annotate a \emph{core} of two sets of sites.
The \emph{popular} set holds sites whose registrable domain is in the Tranco top
1M~\cite{LePochat2019Tranco}, a research ranking of the most popular domains.
Because platform domains carry thousands of sites, we keep at most \capPerDomain{} sites per
domain (those with the most records), which leaves \nPopularSet{} sites.
The \emph{random} set is a uniform sample of \nRandomSet{} sites, drawn with a fixed seed.
The two sets share \nOverlap{} sites, so the core has \nCore{} sites.
Claims about the full registry use only this uniform sample.

\paragraph{Stage 1: endpoint test.}
For each core site, the crawler fetches the homepage and the template filled with the test
query \texttt{web\-search\-actions}.
It obeys robots.txt (RFC~9309) on every redirect hop and skips sites
whose robots.txt cannot be reached.
An endpoint \emph{works} if both requests end in HTTP 200 after at most five redirects.

\paragraph{Stage 2: annotation.}
For each site with a working endpoint, the LLM gemma4-31b-it (temperature 0) reads the record together with the
homepage title, meta description and main text, and returns a genre, topics, items, search
steps and a short description, all in English (Figure~\ref{fig:example} shows an excerpt).
The genre comes from a fixed list of \nGenreLabels{} labels.
We map the \nOffList{} answers outside the list to the matching label.
The \nAnnotated{} sites whose annotation is complete form the \emph{validated core}.

\section{Dataset Analysis}
\label{sec:analysis}

\begin{table}[t]
\caption{Endpoint test (stage 1) per core set, in \% of sites;
the search URL is the template filled with a test query.}
\label{tab:funnel}
\small
\begin{tabular}{@{}lrr@{}}
\toprule
Outcome & Random & Popular \\
\midrule
robots.txt unreachable (skipped) & \funnelRandomRobotsUnreachable & \funnelPopularRobotsUnreachable \\
Homepage fails & \funnelRandomHomeFails & \funnelPopularHomeFails \\
robots.txt disallows homepage & \funnelRandomRobotsHome & \funnelPopularRobotsHome \\
robots.txt disallows search URL & \funnelRandomRobotsSearch & \funnelPopularRobotsSearch \\
Search URL fails & \funnelRandomSearchFails & \funnelPopularSearchFails \\
\textbf{Endpoint works} & \textbf{\funnelRandomWorks} & \textbf{\funnelPopularWorks} \\
\midrule
Sites & \nRandomSet & \nPopularSet \\
\bottomrule
\end{tabular}
\end{table}

\subsection{Adoption and Validity}
Most adopters declare only one endpoint: \nOneSiteDomains{} of the \nDomains{} registrable
domains have a single site.
In the random set, \funnelRandomWorks\% of the declared endpoints work (95\% CI
[\worksRandomLo, \worksRandomHi], Table~\ref{tab:funnel}).
The largest loss comes from sites whose robots.txt returns an error or no response.
Once the crawler may fetch the search URL, the site nearly always answers: \nOkRandom{} of
\nSearchReachedRandom{} random sites (\searchAnswersRandom\%) return HTTP 200.
HTTP 200 is, however, a lower bar than a working search: \covSearchIgnored{} of the
\covSites{} sites in the coverage sample below ignore the query.

\subsection{Genres and Languages}

\begin{table}[t]
\caption{Largest genres (top four per core set) and declared languages of the validated core, in \% of the \nCoreRandom{} random and
\nCorePopular{} popular sites.}
\label{tab:genres}
\small
\setlength{\tabcolsep}{3pt}
\newlength{\gnameW}\settowidth{\gnameW}{Home \& trades}%
\newlength{\grandW}\settowidth{\grandW}{Rand.}%
\newlength{\gpopW}\settowidth{\gpopW}{00.0}\newlength{\gtmpW}\settowidth{\gtmpW}{Pop.}\ifdim\gtmpW>\gpopW\setlength{\gpopW}{\gtmpW}\fi%
\newcolumntype{N}{>{\raggedright\arraybackslash}p{\gnameW}}%
\newcolumntype{R}{>{\raggedleft\arraybackslash}p{\grandW}}%
\newcolumntype{P}{>{\raggedleft\arraybackslash}p{\gpopW}}%
\begin{tabular}{@{}NRP@{\hspace{2em}}NRP@{}}
\toprule
Genre & Rand. & Pop. & Language & Rand. & Pop. \\
\midrule
Business & \genreRandBusiness & \genrePopBusiness & English & \langRandomEn & \langPopularEn \\
Shops & \genreRandShops & \genrePopShops & German & \langRandomDe & \langPopularDe \\
Education & \genreRandEducation & \genrePopEducation & French & \langRandomFr & \langPopularFr \\
Technology & \genreRandTechnology & \genrePopTechnology & Spanish & \langRandomEs & \langPopularEs \\
Home \& trades & \genreRandHome & \genrePopHome & Other & \langRandomOther & \langPopularOther \\
Health & \genreRandHealth & \genrePopHealth & None & \langRandomNone & \langPopularNone \\
\bottomrule
\end{tabular}
\end{table}

Table~\ref{tab:genres} shows that the two core sets cover different parts of the web.
The uniform sample is dominated by small businesses: business services, shops, local trades and
health practices make up the largest genres.
Popular sites lean towards education, technology and news.
Both sets are multilingual: English, the most frequent declared language, covers less than half
of the sites, and many sites declare no language at all.

\subsection{Coverage by Web Search}
\label{sec:coverage}

A site's own search is only worth querying if it finds content that a web search engine does not.
To test this, for \covSites{} random sites, we sent the same queries to the site's own search and to the Brave
Search API restricted to the site with the \texttt{site:} operator, and we compared the site's top
\covSiteTopK{} results with Brave's top \covBraveTopK.
We could read the result pages of \covScoredIdf{} of these sites.
On average, \covMissIdfPct\% (95\% CI \covMissIdfPctLo--\covMissIdfPctHi\%)
of a site's results do not appear in Brave's results, and \covMissLlmPct\%
(\covMissLlmPctLo--\covMissLlmPctHi\%, \covScoredLlm{} sites) with queries that an LLM wrote in
the site's language.

\section{Site-Selection Benchmark}
\label{sec:site-selection}

In \emph{site selection}, a method (a \emph{selector}) receives an information need and ranks the
registry's sites by how likely each site's own search is to return content that satisfies it.
This is the resource-selection task of federated
search~\cite{Demeester2014FedWeb,Wang2025ReSLLM}, but over the \nBenchSites{} sites of the validated
core instead of a small, hand-picked set of engines.

\subsection{Queries, Site Documents and Selectors}
The benchmark has \nQueries{} queries.
\nRealQueries{} of them are real English queries: all \nFedWeb{} of TREC FedWeb
2014~\cite{Demeester2014FedWeb} and \nOrcas{} ORCAS-I queries~\cite{Craswell2020ORCAS,Alexander2022ORCASI}
that are not navigational, that is, they do not name a site.
The other \nGenQueries{} are information needs in \nGenLanguages{} languages, which gemma4-31b-it
wrote from the homepage text of held-out sites.
For such a need, we exclude all sites on the registrable domain of its source site, so that a
selector cannot simply find the source again.
Each site is represented by a short document: the homepage title and meta description together
with the LLM annotation (Section~\ref{sec:construction} and Figure~\ref{fig:example}).

We compare four selectors.
\textbf{BM25}~\cite{Robertson2009BM25} ranks sites by word matching ($k_1=1.2$, $b=0.75$, no
stemming).
\textbf{Dense} retrieval embeds queries and site documents as vectors with
Octen-Embedding-8B~\cite{Octen2025Embedding} and ranks sites by cosine similarity.
\textbf{Rerank} re-scores the union of the BM25 and dense top 50 with the LLM reranker
Qwen3-Reranker-4B~\cite{Zhang2025Qwen3Embedding}.
The baseline \textbf{Popularity} orders the BM25 top 50 by Tranco rank, unranked sites last.
All selectors use library defaults, and none is tuned on the benchmark.

\subsection{Relevance Judgments}
We judge a \emph{pool}: the top 10 of the four selectors and of the six runs with other site
representations at the end of this section, \nJudgedPairs{} query--site pairs in total.
Three open-weight LLM judges from three model families (gpt-oss-120b, DeepSeek-V4-Flash,
Mistral-Medium-3.5) rate each pair on a 0--3 scale; the final label is the grade that at least
two judges give, or else the median.
None of the judges is the annotation model.
Our main measure is nDCG@10, which rewards relevant sites near the top of the ranking (gain
$2^\ell-1$ for label $\ell$).
A site outside the pool counts as not relevant, which can only lower the score of a run that was
not pooled.
We give 95\% bootstrap confidence intervals over queries and compare runs with two-sided paired
randomization tests, with the Holm correction when several runs are compared with one baseline.
We skip queries without any relevant judged site, leaving \nqAll{} of \nQueries{}.

We check these labels against two independent references on a fixed sample of pooled pairs:
Claude Opus 5.5 with the same prompt labels \nPairsOpus{} pairs, and an IR expert labels
\nPairsHuman{} of them.
The judge majority agrees with Opus at a quadratic-weighted Cohen's $\kappa$ of \kappaQuadOpus{}
[\kappaQuadOpusLo, \kappaQuadOpusHi] and with the expert at \kappaQuadHuman{}
[\kappaQuadHumanLo, \kappaQuadHumanHi].
Both values pass 0.6, a common bar for substantial agreement, and the judges agree with the expert
more than Opus does (\kappaQuadOpusHuman).
Because the annotation feeds both the selectors and the judges, a judge could reward its wording
rather than the site's content, but Opus labels \nPairsViews{} pairs from the raw homepage as it does
from the annotation ($\kappa=\kappaViews$, as high as two runs with the same view,
\kappaSameView).

\begin{table}[t]
\caption{Site selection: nDCG@10 with 95\% bootstrap confidence intervals in brackets (leading
zero dropped), per core set or query source; $n$ is the number of scored queries.}
\label{tab:rq2}
\small
\setlength{\tabcolsep}{1.5pt}
\begin{tabular}{@{}lllll@{}}
\toprule
Slice ($n$) & Popularity & BM25 & Dense & Rerank \\
\midrule
All (\nqAll) & \cell{All}{Popularity} & \cell{All}{BM} & \cell{All}{Dense} & \bcell{All}{Rerank} \\
Popular (\nqPopular) & \cell{Popular}{Popularity} & \cell{Popular}{BM} & \cell{Popular}{Dense} & \bcell{Popular}{Rerank} \\
Random (\nqRandom) & \cell{Random}{Popularity} & \cell{Random}{BM} & \cell{Random}{Dense} & \bcell{Random}{Rerank} \\
Real (\nqReal) & \cell{Real}{Popularity} & \cell{Real}{BM} & \cell{Real}{Dense} & \bcell{Real}{Rerank} \\
Generated (\nqGenerated) & \cell{Generated}{Popularity} & \cell{Generated}{BM} & \cell{Generated}{Dense} & \bcell{Generated}{Rerank} \\
\bottomrule
\end{tabular}
\end{table}

\subsection{Results}
Table~\ref{tab:rq2} shows a clear order: rerank is best, followed by dense, BM25 and popularity.
Each step from BM25 to dense and from dense to rerank is significant on both core sets
($p<\pStepsBound$, paired randomization test, one comparison each).
On the real queries, whose wording gemma4-31b-it cannot share with its annotations, the order is
the same.
BM25 fails mainly on vocabulary mismatch, for example on non-English queries against English
annotations (\bmNonEnglish{} vs \bmEnglish).

The order holds when a single judge replaces the majority label (rerank \singleJudgeRerankMin{} to
\singleJudgeRerankMax) and when we keep only one site per popular domain.
A run left out of the pool loses \looDropMin{} to \looDropMax{} nDCG@10, so new runs need the
judging tool that we release.

\paragraph{Site representation.}
The LLM annotation pays off.
With raw homepage text instead (title, meta description, first 1,500 characters of the main
text), nDCG@10 falls by \dropHomepageDense{} for dense and by \dropHomepageRerank{} for
rerank.
With query-based sampling~\cite{Callan2001QBS}, which describes a site by the results of two probe
queries to its search (only \qbsShare\% of sites return any), it falls by \dropQbsDense{} and
\dropQbsRerank.
All drops are significant ($p_\text{Holm}<\pRepresentationBound$), and BM25 changes least
(\dropHomepageBM{} and \dropQbsBM).

\section{Availability, Ethics, Limitations}
\label{sec:limitations}

\noindent\textit{Availability.}\enspace
The registry, the benchmark (queries, site documents, runs, judgments and judge prompt) and the
code are on Hugging Face under CC BY 4.0 and on GitHub under the MIT licence.
The licence covers our own work.
The search service uses the BM25 selector, the fastest one.
Releases are versioned, and we plan to rebuild the registry from each new WDC release.
The code fills in the real queries from the original TREC FedWeb and ORCAS-I files.

\textit{Ethical use.}\enspace
Our crawl obeys robots.txt and sends at most one request per second to each host, and agents that
query many sites should do the same.
Result pages are third-party content, so agents should treat their text as data, not as
instructions.
The release holds no page body text and no data about visitors, and owners can ask us to remove
their site.

\textit{Limitations.}\enspace
Common Crawl and WDC favour English (\ccEnglishPct\% of
pages~\cite{CCStats2026}), and the registry inherits this bias.
LLMs write the annotations, the generated queries and the labels.
Opus found \annGenreCorrectPct\% of genres and \annDescFaithfulPct\% of descriptions fully right on
\annCheckN{} random sites, but the generated queries are not checked.
The coverage gap rests on one web search engine (Brave).

\section{Conclusion}
WebSearchActions is a first step towards truly federated search over the open web: it turns the
SearchAction markup that websites declare into a registry of site search endpoints that agents can
select and call.
Site search is worth calling, since on average \covMissIdfPct\% of a site's top results are missing
from site-restricted web search, and choosing the right site is hard for word matching (nDCG@10
\ndcgAllBM) but much easier for an LLM reranker (\ndcgAllRerank).
The step is small: we validate and describe only \annotatedSharePct\% of the declared sites, and we
do not yet merge results across sites or measure what agents gain.
In future work, we will extend validation and annotation to the full registry, merge results and
evaluate agents end to end, and we hope to start a discussion about federated site search.

\begin{acks}
This work was funded by the Bavarian State Ministry of Economic Affairs, Regional Development,
and Energy (StMWi) under the funding code VAL-2505-0003.
\end{acks}

\bibliographystyle{ACM-Reference-Format}

\end{document}